\PassOptionsToPackage{final}{graphicx}
\documentclass[aps,showkeys,preprint]{revtex4}
\usepackage{amsmath, amssymb, graphicx}
\usepackage{amsmath}
\usepackage{color}
\usepackage{amssymb}
\usepackage{graphicx}
\usepackage[utf8]{inputenc}
\usepackage[english]{babel}
\usepackage{textcomp}
\usepackage{color}
\DeclareMathOperator{\sech}{sech}

\usepackage[caption=false]{subfig}
\usepackage[final]{graphicx}

\usepackage{bm}
\usepackage{color}
\usepackage{slashed}
\usepackage{latexsym}

\begin{document}

    \title{Electron-Positron Pair Creation in Amplitude-Modulated Sauter Pulse Trains}


\author{Deepak Sah$^{1,2}$ \footnote{Corresponding author. 
\newline
E-mail: dsah129@gmail.com}}
\author{Manoranjan P. Singh$^{1,2}$}

\affiliation{$^{1}$ Raja Ramanna Centre for Advanced Technology, Indore 452013, India}

\affiliation{$^{2}$ Homi Bhabha National Institute, 
Training School Complex, Anushakti Nagar, Mumbai 400094, India}

    \begin{abstract}

We study electron–positron pair production from the quantum vacuum in alternating-sign Sauter pulse trains with two alternating field amplitudes, \(E_a\) and \(E_b\), using the quantum kinetic (Vlasov) approach. We consider pulse trains with \(N=6\) and \(N=12\) and compare equal-amplitude cases (\(E_a=E_b=E_0\)) with unequal-amplitude cases (\(\eta=E_a/E_b\neq 1\)). For equal-amplitude trains, the momentum spectra are approximately symmetric under \(p_3\to -p_3\) and show comb-like interference peaks. Their number, spacing, and overall shape depend on the field strength \(E_0\). In contrast, unequal-amplitude trains produce asymmetric spectra, with changes in the number, positions, and heights of the peaks. The spectral weight is also redistributed between positive and negative values of \(p_3\). For fixed \(E_b=0.20E_c\), changing \(E_a\) from \(0.10E_c\) to \(0.15E_c\) modifies the spectral envelope and peak structure. These results show that changing the pulse amplitudes can modify the interference pattern and momentum-space asymmetry of the produced particles within the spatially homogeneous model.

\end{abstract}

\date{\today}
\maketitle


\section{Introduction}

The Schwinger effect—the nonperturbative production of electron–positron pairs from the quantum vacuum in a strong electromagnetic field—is a fundamental prediction of quantum electrodynamics (QED)~\cite{Sauter:1931zz,Heisenberg:1936nmg,Schwinger:1951nm}. It reflects the instability of the quantum vacuum in sufficiently strong electric fields, characterized by the critical field strength
$E_{\mathrm{c}}=\frac{m^{2}}{|e|}\simeq 1.3\times10^{16}\,\mathrm{V/cm}.$
The corresponding laser intensity, $I_{\mathrm{cr}}\sim10^{29}\,\mathrm{W/cm^{2}}$, remains far beyond current experimental capabilities~\cite{Yoon:2021ony}, making the direct observation of Schwinger pair production a longstanding challenge in strong-field physics.

In contrast, pair creation in the perturbative multiphoton regime has been observed experimentally, most notably in the SLAC E-144 experiment~\cite{Burke:1997ew}. This has motivated extensive theoretical investigations of intermediate regimes and mechanisms that may enhance pair production at subcritical field strengths. One prominent example is the dynamically assisted Schwinger mechanism, in which a weak, rapidly varying field component is superimposed on a strong, slowly varying background, potentially enhancing the pair-production yield exponentially~\cite{Schutzhold:2008pz}. More generally, structured external fields have been investigated as a means of modifying vacuum decay probabilities, with renewed interest driven by the development of high-intensity laser facilities, including ELI and XFEL-based platforms~\cite{Aleksandrov:2022wcz,eli,Fedotov:2022ely,exwatt,Ringwald:2001ib}.

Theoretical approaches to pair production in external fields include semiclassical methods, such as the Wentzel–Kramers–Brillouin (WKB) approximation~\cite{Brezin:1970xf,Kim:2003qp} and the worldline-instanton technique~\cite{Kim:2000un}, as well as quantum kinetic approaches, including the quantum Vlasov equation (QVE)~\cite{Bloch:1999eu,Schmidt:1998vi}, the low-density approximation~\cite{Blaschke:2012vf}, and the Dirac–Heisenberg–Wigner (DHW) formalism~\cite{Bialynicki-Birula:1991jwl,Hebenstreit:2010vz}. Brezin and Itzykson studied pair production in spatially homogeneous, time-dependent electric fields using the WKB approximation, deriving results for different regimes of the Keldysh adiabaticity parameter, $\gamma=m\omega/(|e|E)$, which depends on the field frequency $\omega$ and strength $E$~\cite{Brezin:1970xf}. Subsequent studies using quantum kinetic methods have examined pair production in short laser pulses, including configurations with subcycle structure, and demonstrated that the resulting momentum spectra are sensitive to the parameters of the applied field~\cite{Dumlu:2011rr,Sah:2025mgf,Banerjee:2018azr,Sah:2025gsh,Sah:2024qcs,Sah:2026oev,sah:2026grb}.

Beyond the total pair-production yield, the momentum distribution provides
information about the dynamics induced by the time-dependent background
field~\cite{Aleksandrov:2019ddt,Sah:2026oev,Kohlfurst:2017git,Sah:2023jlz,Sah:2025cyv}. In particular,
multipulse fields can generate interference patterns that depend on the
temporal arrangement of the constituent pulses. Akkermans and Dunne
demonstrated that an alternating-sign train of \(N\) identical pulses produces
Ramsey-type interference in momentum space, characterized by comb-like
fringes, with the total yield enhanced coherently under the conditions
studied~\cite{Akkermans:2011yn}. Subsequent investigations have examined the
influence of pulse number, temporal separation, and relative phase on these
interference patterns and on the population of specific momentum
modes~\cite{Granz:2019sxb,Hebenstreit:2014lra,Jansen:2016crq}.

Multipulse interference in strong-field pair production has since been
investigated for several classes of time-dependent electric fields. Studies of
multipulse trains with temporal oscillations have examined the role of pulse
number and temporal structure~\cite{Li:2023fyr}; phase-coherent enhancement
and symmetry breaking have been analyzed in multipulse Schwinger pair
production~\cite{Olugh:2026bii}; and multiple-slit and dynamically assisted
configurations have been considered in Ref.~\cite{Li:2014psw}. Together,
these studies establish that the momentum spectrum is sensitive to the
temporal structure of the external field, and the effects of alternating
pulse amplitudes must therefore be assessed in the context of these
established results.

These studies largely assume that all pulses have identical amplitudes. In
realistic multibeam or multipulse arrangements, however, successive pulses
need not carry identical amplitudes---for example, self-amplified spontaneous
emission (SASE) free-electron lasers can exhibit pulse-to-pulse amplitude
fluctuations~\cite{Saldin:2002zs,Yi:2025cpr}, and the effects of temporal
randomness on vacuum pair production have recently attracted
attention~\cite{Sah:2025tmw}. Synchronization imperfections and shot-to-shot
variations in multipulse setups may also lead to departures from uniformity
in practice ~\cite{Sah:2026xbq}. In the present work we do not attempt to model these
imperfections quantitatively. Instead, we introduce unequal amplitudes as a
controlled theoretical variation of the pulse train, which allows us to
isolate how the ratio of successive pulse amplitudes affects the
momentum-space interference pattern and the symmetry of the resulting
particle distribution.

In this work, we consider alternating-sign Sauter pulse trains in which the
pulse amplitudes alternate between two levels, \(E_a\) and \(E_b\), and we
examine how the ratio \(\eta = E_a/E_b\) affects the longitudinal momentum
distribution. For \(N=6\) and \(N=12\) pulses we compare the equal-amplitude
case \(E_a=E_b=E_0\) with unequal-amplitude cases. In particular, for fixed
\(E_b\), varying \(E_a\) isolates the effect of \(\eta\) while the remaining
field parameters are held fixed.

The paper is organized as follows. In Sec.~II, we outline the theoretical framework based on the quantum kinetic (Vlasov) equation. Section~III presents our numerical results for symmetric and asymmetric pulse trains and discusses the resulting momentum spectra. Finally, Sec.~IV summarizes our conclusions. 


\section{Theoretical Framework: Quantum Vlasov Equation}


To describe the vacuum pair creation, we employ the Quantum Vlasov Equation (QVE) formalism, which provides a kinetic description of particle production in strong external fields. This approach is derived from the Dirac equation in the presence of a time-dependent electric field via a canonical Bogoliubov transformation between the in- and out-vacuum states~\cite{Kluger:1992gb,Eisenberg:1991pp,Sah:2025nbd}.

We consider a spatially homogeneous electric field directed along the
$z$-axis,
\begin{equation}
\mathbf{E}(t)=(0,0,E(t)).
\end{equation}
Such a field provides an idealized description of the electric field
near an antinode of a standing wave formed by counter-propagating,
linearly polarized laser pulses. The spatially homogeneous
approximation is useful for isolating temporal effects in pair
production, but it does not establish that an arbitrary time-dependent
field profile can be generated by a particular laser configuration.
In particular, the pulse sequence considered below is prescribed
theoretically, and its experimental implementation is not investigated
in the present work.

Working in the temporal gauge, $A_0=0$, we write
\begin{equation}
A^\mu(t)=(0,0,0,A(t)),
\qquad
E(t)=-\dot{A}(t).
\end{equation}


The evolution of the single-particle distribution function
$f(\mathbf{p},t)$ is governed by the integro-differential QVE
\cite{Schmidt:1998vi},
\begin{align}
\frac{d f(\bm{p},t)}{d t} = 
\frac{1}{2} \frac{e E(t)\,\varepsilon_\perp}{\omega^2(\bm{p},t)}
\int_{t_0}^{t} dt' \,
\frac{e E(t')\,\varepsilon_\perp}{\omega^2(\bm{p},t')}
\left[1 - 2 f(\bm{p},t')\right]
\cos \!\left[ 2 \int_{t'}^{t} d\tau \, \omega(\bm{p},\tau) \right],
\end{align}
where $\bm{p}=(\bm{p}_\perp,p_3)$ is the canonical momentum,
\begin{equation}
\varepsilon_\perp = \sqrt{m^{2} + p_\perp^{2}}, 
\qquad
\omega(\bm{p},t) = \sqrt{\varepsilon_\perp^{2} + \left[p_3 - e A(t)\right]^{2}}
\end{equation}
is the instantaneous total energy.  
The factor $\left[1 - 2 f(\bm{p},t')\right]$ accounts for Pauli blocking, while the non-local time integral encodes the non-Markovian memory effects characteristic of quantum tunneling~\cite{Schmidt:1998zh}.

\subsection*{Reformulation as a system of ordinary differential equations}

For efficient numerical integration, the QVE can be reformulated as a system of first-order ordinary differential equations by introducing two auxiliary functions $u(\bm{p},t)$ and $v(\bm{p},t)$:
\begin{align}
u(\bm{p},t) &= \int_{t_0}^{t} dt' \, W(\bm{p},t')\left[1 - 2 f(\bm{p},t')\right] 
\cos\!\left[2\Theta(\bm{p};t',t)\right], \\
v(\bm{p},t) &= \int_{t_0}^{t} dt' \, W(\bm{p},t')\left[1 - 2 f(\bm{p},t')\right]
\sin\!\left[2\Theta(\bm{p};t',t)\right],
\end{align}
where
\begin{equation}
W(\bm{p},t) = \frac{e E(t)\,\varepsilon_\perp}{\omega^{2}(\bm{p},t)}, 
\qquad
\Theta(\bm{p};t',t) = \int_{t'}^{t} d\tau \, \omega(\bm{p},\tau).
\end{equation}

The QVE then reduces to the coupled system~\cite{Pervushin:2006vh,Schmidt:1998zh}:
\begin{align}
\frac{d f}{d t} &= \frac{1}{2} W(\bm{p},t)\, u(\bm{p},t), \\
\frac{d u}{d t} &= W(\bm{p},t)\left[1 - 2 f(\bm{p},t)\right] - 2 \omega(\bm{p},t)\, v(\bm{p},t), \\
\frac{d v}{d t} &= 2 \omega(\bm{p},t)\, u(\bm{p},t).
\end{align}

The system is solved with vacuum initial conditions,
\begin{equation}
f(\bm{p},-\infty) = u(\bm{p},-\infty) = v(\bm{p},-\infty) = 0.
\end{equation}

\subsection*{Electric-field model}

We consider a spatially homogeneous, time-dependent electric field composed of \(N\) Sauter pulses with alternating polarity and two possible field amplitudes. The electric field and the corresponding vector potential are given by
\begin{align}
E(t) &= \sum_{k=1}^{N} (-1)^{k-1} E_k \,
\sech^{2}\!\left(\frac{t + \Delta_k}{\tau}\right), \\
A(t) &= -\tau \sum_{k=1}^{N} (-1)^{k-1} E_k \,
\tanh\!\left(\frac{t + \Delta_k}{\tau}\right),
\label{eq:Et}
\end{align}
where \(N\) is the total number of pulses and \(E_k\) denotes the amplitude of the \(k\)-th pulse. The factor \((-1)^{k-1}\) ensures that successive pulses have opposite polarity. The temporal positions of the pulses are determined by
\begin{equation}
\Delta_k = \frac{[2(k-1)-(N-1)]T}{2},
\end{equation}
where \(T\) is the temporal separation between neighbouring pulses and \(\tau\) characterizes the duration of each pulse.

To investigate the effect of amplitude asymmetry, we consider pulse trains
whose successive amplitudes alternate between two values, \(E_a\) and
\(E_b\). The amplitude of the \(k\)-th pulse is therefore
\begin{equation}
\label{eq:Ek}
E_k =
\begin{cases}
E_a, & k \ \text{odd},\\[2pt]
E_b, & k \ \text{even},
\end{cases}
\end{equation}
while the polarity alternation continues to be determined independently by
the factor \((-1)^{k-1}\) in Eq.~\eqref{eq:Et}. We characterize the
amplitude asymmetry by the ratio
\begin{equation}
\label{eq:eta}
\eta = \frac{E_a}{E_b}.
\end{equation}
The equal-amplitude case corresponds to \(E_a=E_b\equiv E_0\), i.e.\
\(\eta=1\), whereas \(\eta\neq1\) describes unequal pulse amplitudes. In
the present study we compare equal- and unequal-amplitude pulse trains for
\(N=6\) and \(N=12\), keeping the pulse duration \(\tau\) and the temporal
separation \(T\) fixed, and examine how the prescribed amplitude sequence
affects the longitudinal momentum distribution and its interference
structure.

Unequal pulse amplitudes are introduced here as a controlled theoretical
variation, motivated in part by possible pulse-to-pulse amplitude
variations in realistic laser fields; they are not intended as a
quantitative model of generic experimental imperfections. In particular,
we do not specify a laser arrangement that would generate the exact
Sauter-pulse sequence used here. Establishing the experimental feasibility
of this sequence would require a separate analysis of the laser
configuration, the temporal pulse shaping, and the spatial dependence of
the electromagnetic field. The present model is therefore intended to
isolate the effects of amplitude modulation within the spatially
homogeneous approximation.

\begin{figure}[t]
\begin{center}
{
\includegraphics[width = 4.1525in]{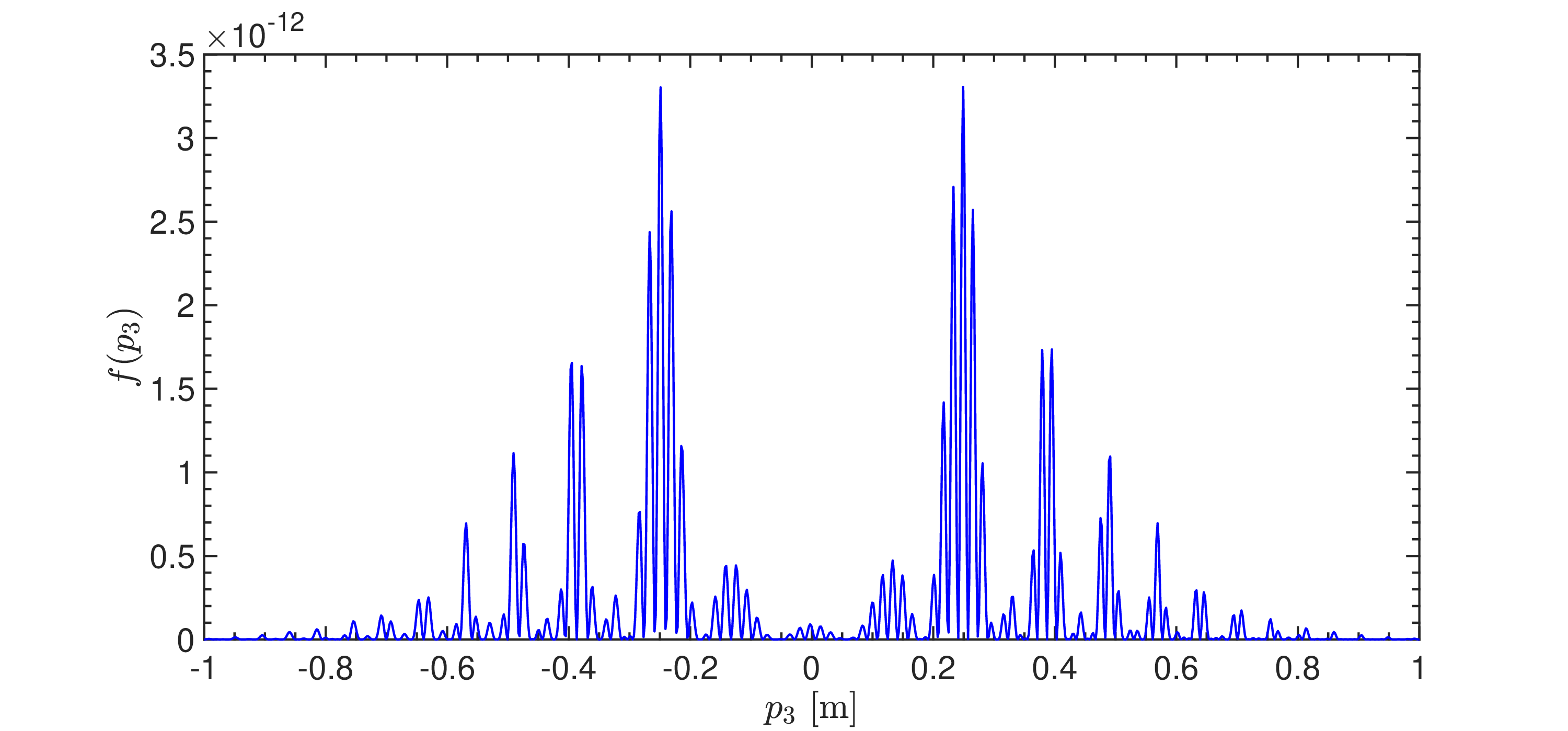}
}
\caption{The longitudinal momentum spectrum of created electron-positron pairs in an alternating-sign electric field $E(t)$ for $N=6$, $E_0 = 0.1 E_c$. The transverse momentum is set to zero, and all quantities are expressed in units of the electron mass. The field parameters are $\tau = 20~[m^{-1}], T = 200.2~[m^{-1}]$.}
\label{n_6_samE_a0}
\end{center}
\end{figure}

\begin{figure}[t]
\begin{center}
{
\includegraphics[width = 4.1525in]{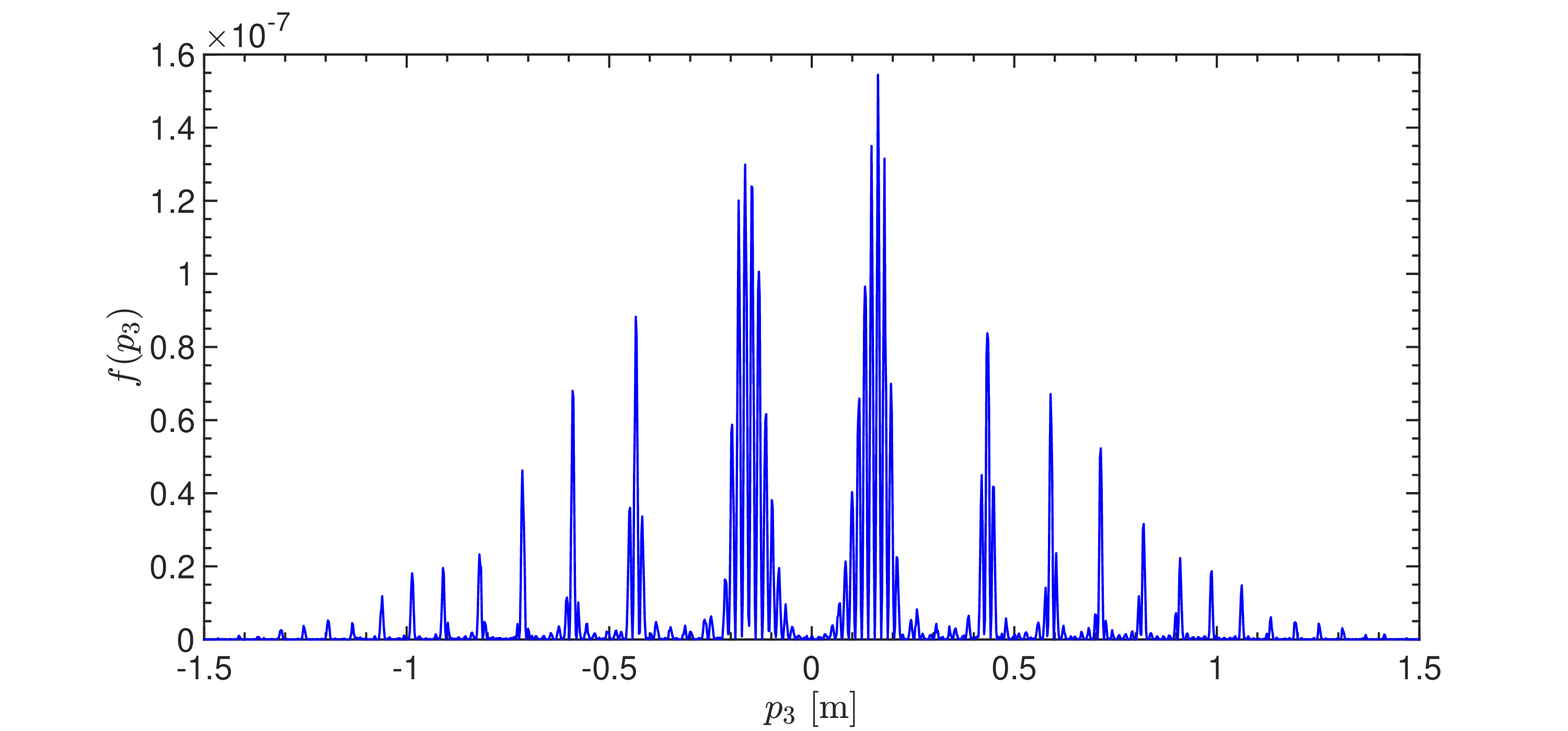}
}
\caption{The longitudinal momentum spectrum of created electron-positron pairs in an alternating-sign electric field $E(t)$ for $N=6$, $E_0= 0.15 E_c$. The transverse momentum is set to zero, and all quantities are expressed in units of the electron mass. The field parameters are $\tau = 20~[m^{-1}], T = 200.2~[m^{-1}]$.}
\label{n_6_samE_a5}
\end{center}
\end{figure}

\begin{figure}[t]
\begin{center}
{\includegraphics[width = 4.1525in]{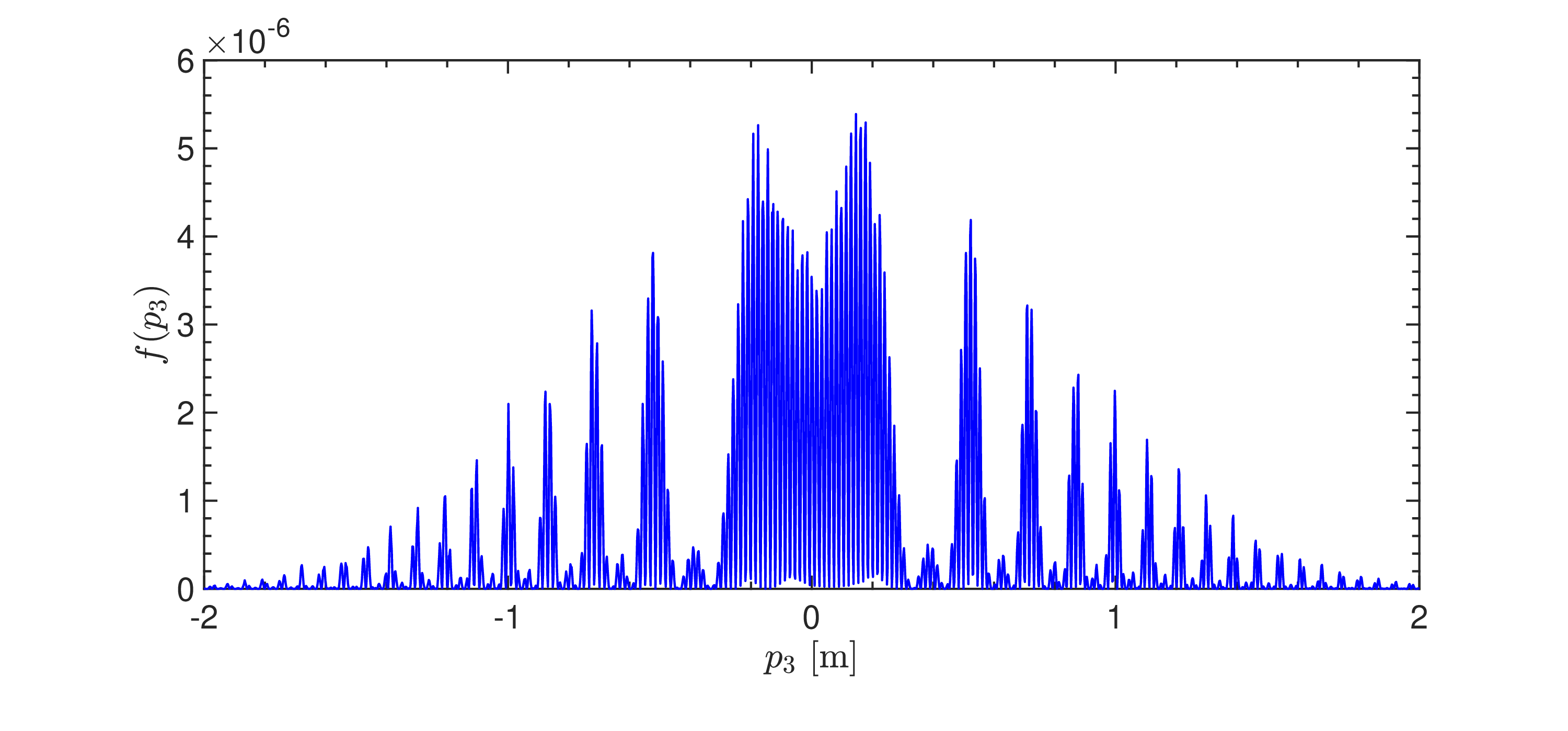}
}
\caption{The longitudinal momentum spectrum of created electron-positron pairs in an alternating-sign electric field $E(t)$ for $N=6$, $ E_0 = 0.20 E_c$. The transverse momentum is set to zero, and all quantities are expressed in units of the electron mass. The field parameters are $\tau = 20~[m^{-1}], T = 200.2~[m^{-1}]$.}
\label{n_6_samE_b0}
\end{center}
\end{figure}

\begin{figure}[t]
\begin{center}
\includegraphics[width = 4.1525in]{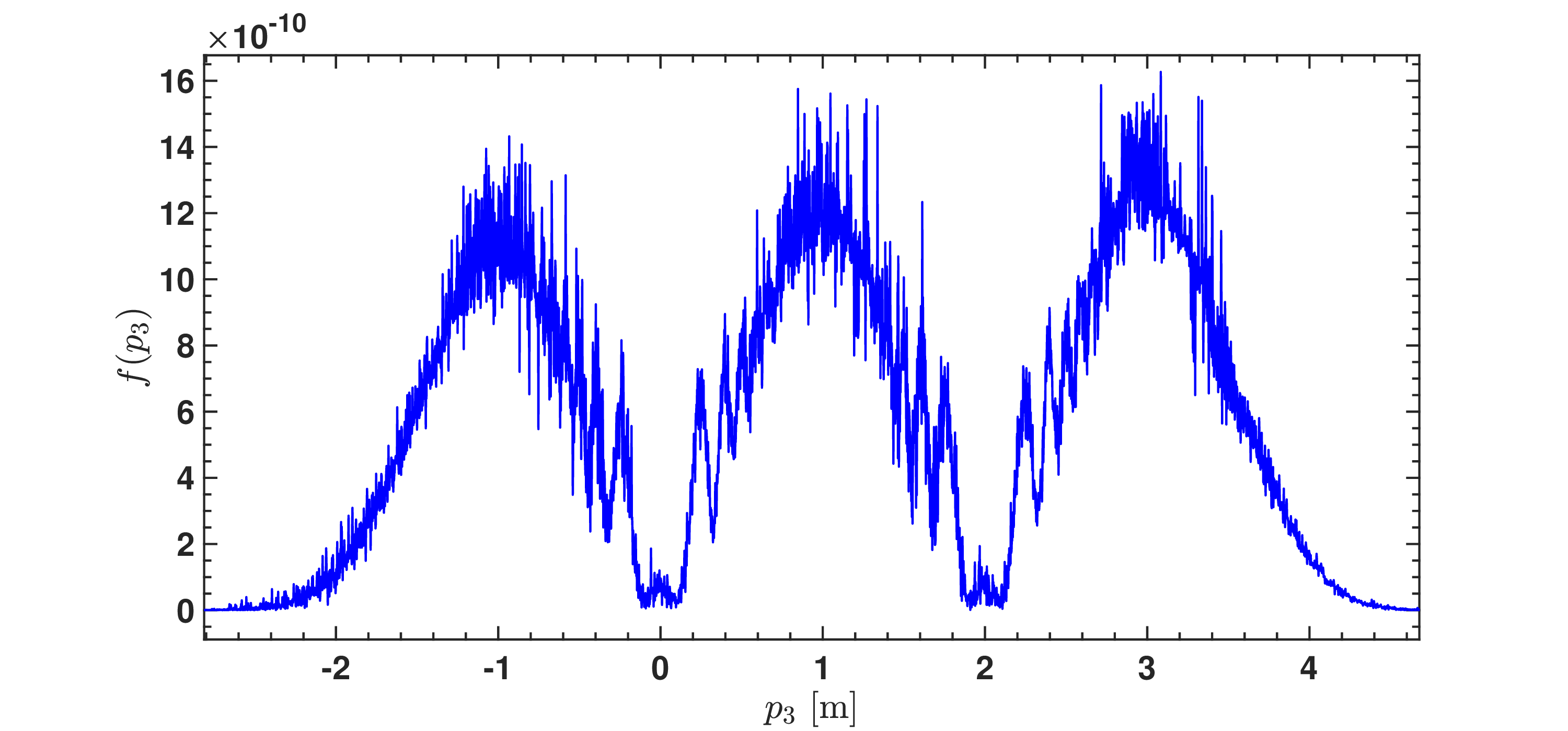}
\caption{The longitudinal momentum spectrum of created electron-positron pairs in an alternating-sign electric field $E(t)$ for $N=6$ and $E_a = 0.10 E_c$, $E_b = 0.15 E_c$. The transverse momentum is set to zero, and all quantities are expressed in units of the electron mass. The field parameters are $\tau = 20~[m^{-1}], T = 200.2~[m^{-1}]$.}
\label{n_6_E1_10_E2_15}
\end{center}
\end{figure}

\begin{figure}[t]
\begin{center}
{\includegraphics[width = 4.1525in]{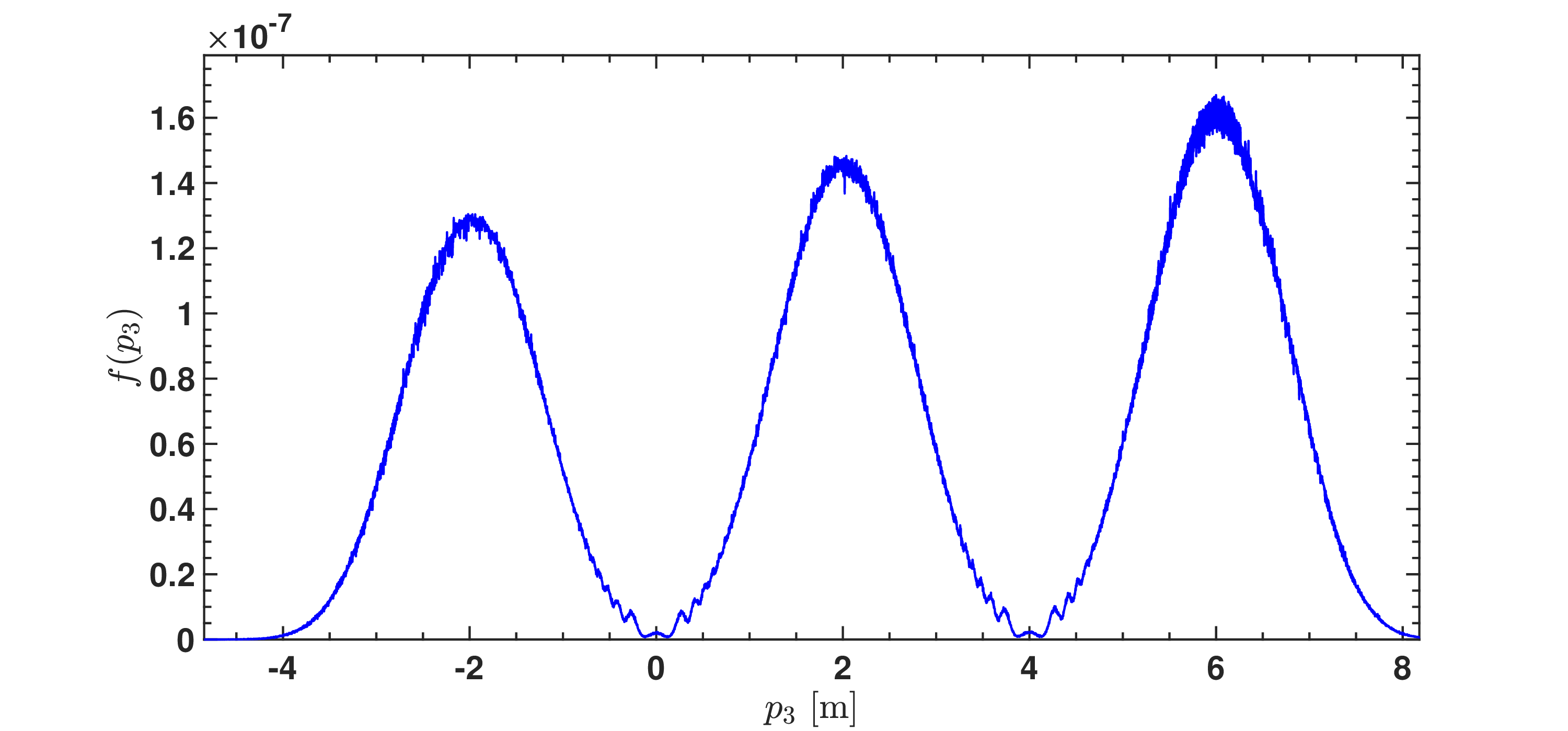}}
\caption{The longitudinal momentum spectrum of created electron-positron pairs in an alternating-sign electric field $E(t)$ for $N=6$ and $E_a = 0.1 E_c$, $E_b = 0.2 E_c$. The transverse momentum is set to zero, and all quantities are expressed in units of the electron mass. The field parameters are $\tau = 20~[m^{-1}], T = 200.2~[m^{-1}]$.}
\label{n_6_E1_10_E2_20}
\end{center}
\end{figure}

\begin{figure}[t]
\begin{center}
\includegraphics[width = 4.1525in]{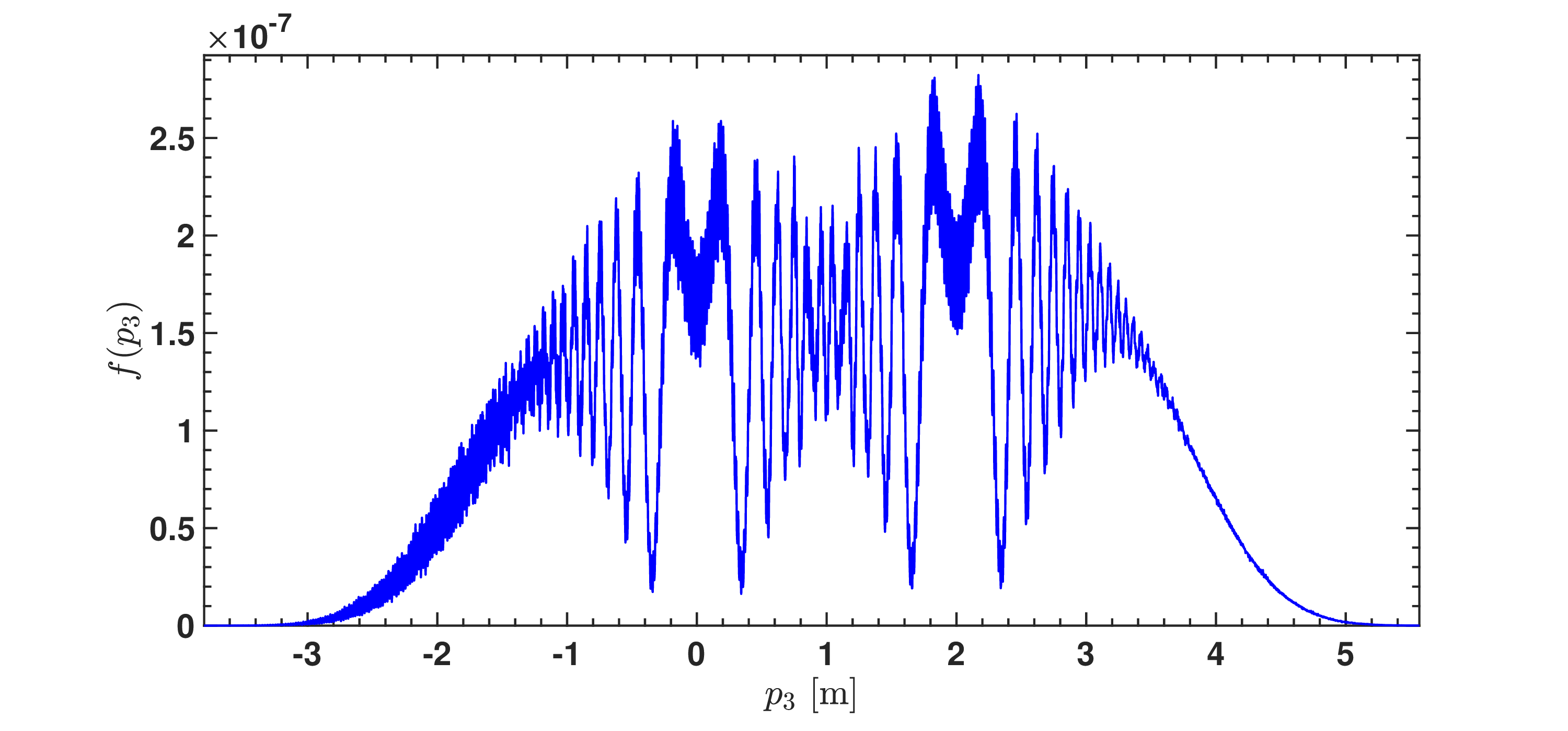}
\caption{The longitudinal momentum spectrum of created electron-positron pairs in an alternating-sign electric field $E(t)$ for $N=6$ and $E_a = 0.15 E_c$, $E_b = 0.2 E_c$. The transverse momentum is set to zero, and all quantities are expressed in units of the electron mass. The field parameters are $\tau = 20~[m^{-1}], T = 200.2~[m^{-1}]$.}
\label{n_6_E1_15_E2_20}
\end{center}
\end{figure}



\begin{figure}[t]
\begin{center}
\includegraphics[width = 4.1525in]{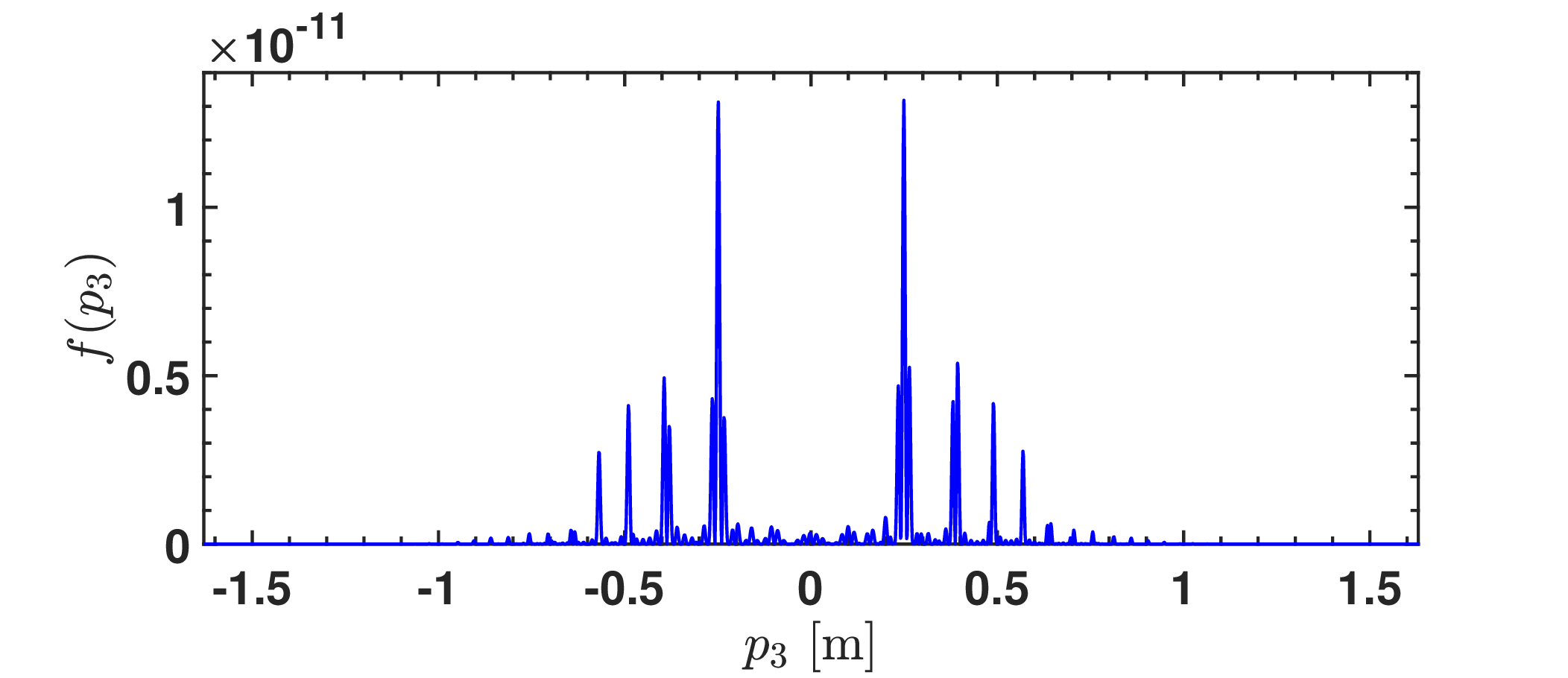}
\caption{The longitudinal momentum spectrum of created electron-positron pairs in an alternating-sign electric field $E(t)$ for $N=12$ and $E_0= 0.10E_c$. The transverse momentum is set to zero, and all quantities are expressed in units of the electron mass. The field parameters are $\tau = 20~[m^{-1}], T = 200.2~[m^{-1}]$.}
\label{n_12_samE_a0}
\end{center}
\end{figure}


\begin{figure}[t]
\begin{center}
\includegraphics[width = 4.1525in]{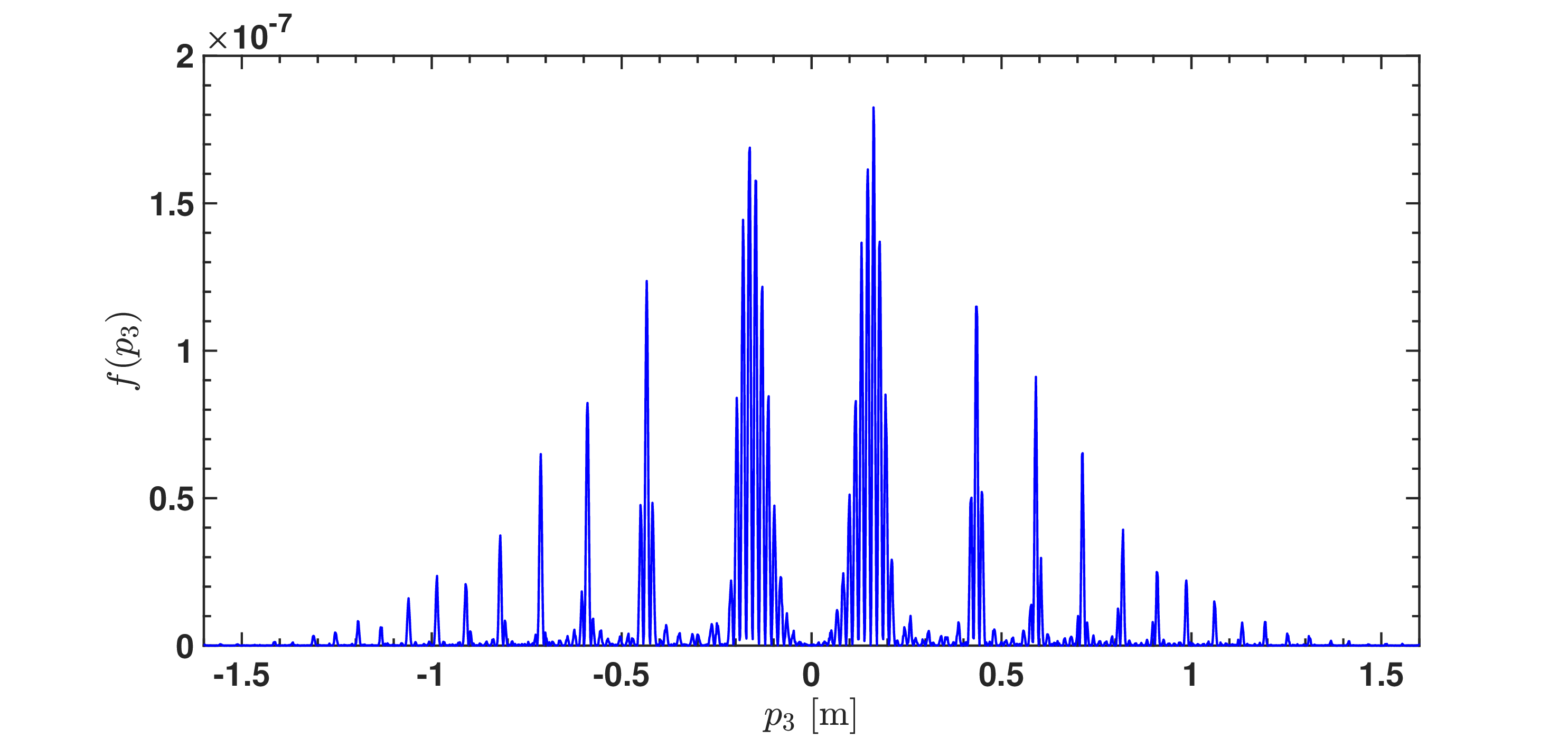}
\caption{The longitudinal momentum spectrum of created electron-positron pairs in an alternating-sign electric field $E(t)$ for $N=12$ and $E_0= 0.15 E_c$. The transverse momentum is set to zero, and all quantities are expressed in units of the electron mass. The field parameters are $\tau = 20~[m^{-1}], T = 200.2~[m^{-1}]$.}
\label{n_12_samE_a5}
\end{center}
\end{figure}

\begin{figure}[t]
\begin{center}
\includegraphics[width = 4.1525in]{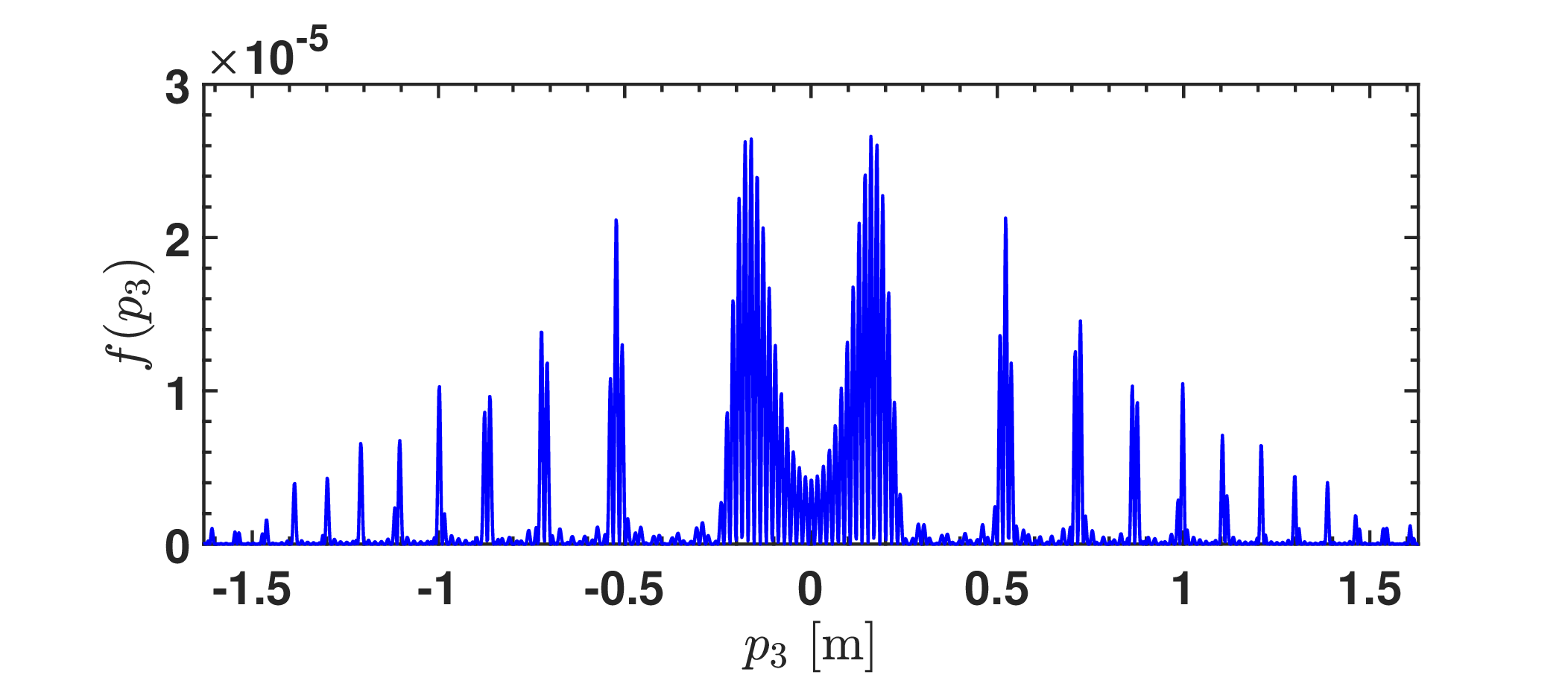}
\caption{The longitudinal momentum spectrum of created electron-positron pairs in an alternating-sign electric field $E(t)$ for $N=12$ and $E_a = E_b = 0.20 E_c$. The transverse momentum is set to zero, and all quantities are expressed in units of the electron mass. The field parameters are $\tau = 20~[m^{-1}], T = 200.2~[m^{-1}]$.}
\label{n_12_samE_b0}
\end{center}
\end{figure}

\begin{figure}[t]
\begin{center}
\includegraphics[width = 4.1525in]{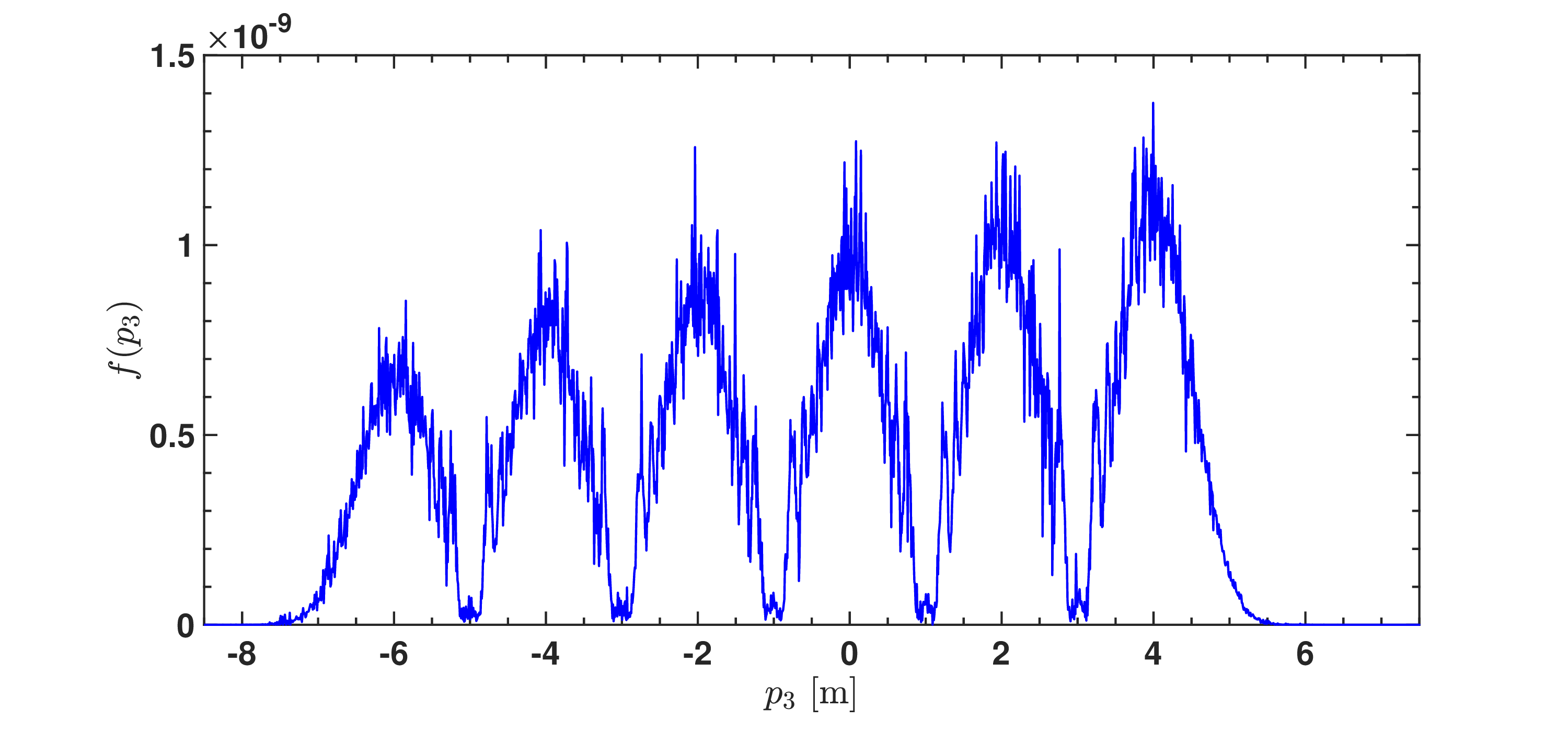}
\caption{The longitudinal momentum spectrum of created electron-positron pairs in an alternating-sign electric field $E(t)$ for $N=12$ and $E_a = 0.1 E_c$, $E_b = 0.15 E_c$. The transverse momentum is set to zero, and all quantities are expressed in units of the electron mass. The field parameters are $\tau = 20~[m^{-1}], T = 200.2~[m^{-1}]$.}
\label{n_12_E1_10_E2_15}
\end{center}
\end{figure}

\begin{figure}[t]
\begin{center}
\includegraphics[width = 4.1525in]{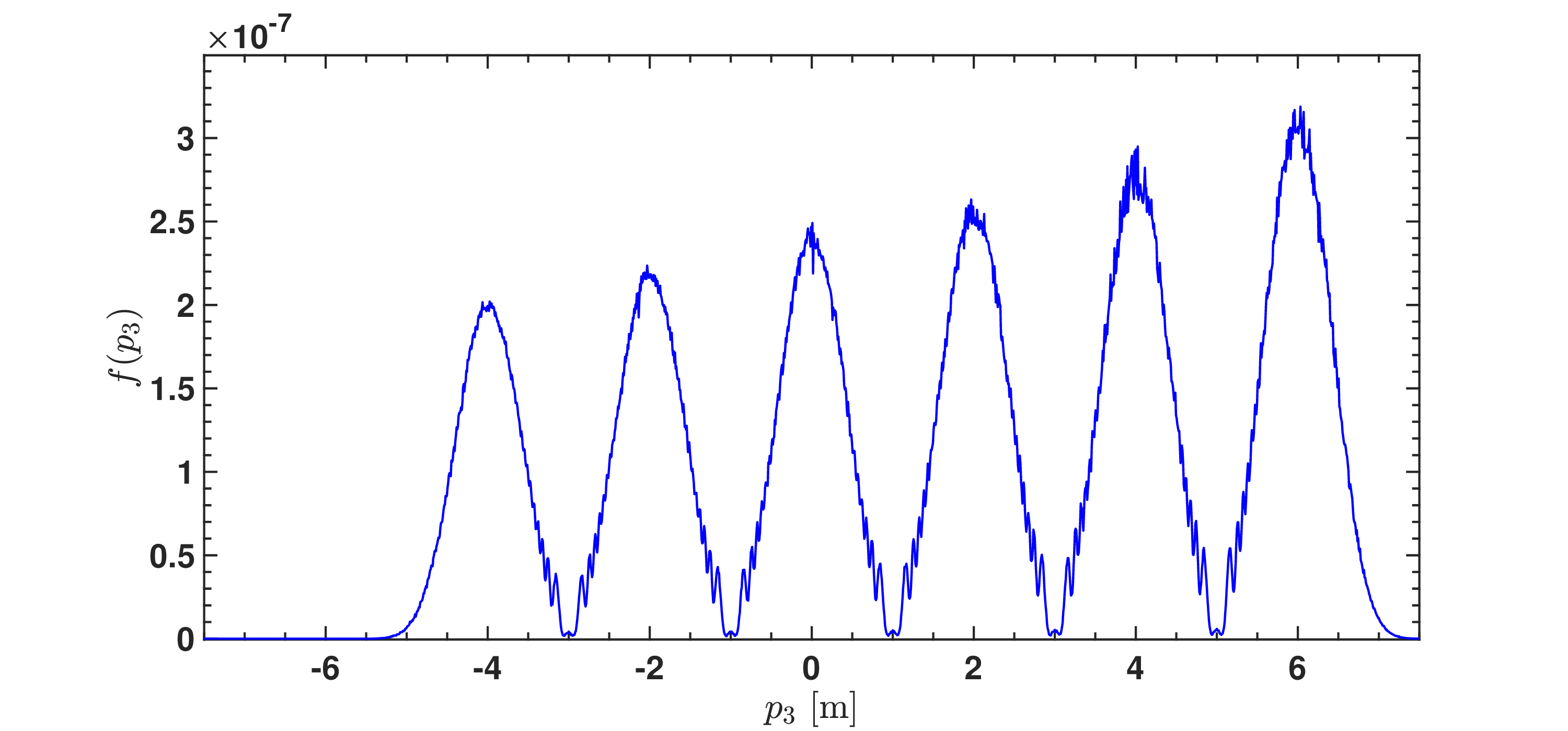}
\caption{The longitudinal momentum spectrum of created electron-positron pairs in an alternating-sign electric field $E(t)$ for $N=12$ and $E_a = 0.1 E_c$, $E_b = 0.2 E_c$. The transverse momentum is set to zero, and all quantities are expressed in units of the electron mass. The field parameters are $\tau = 20~[m^{-1}], T = 200.2~[m^{-1}]$.}
\label{n_12_E1_10_E2_20}
\end{center}
\end{figure}

\begin{figure}[t]
\begin{center}
\includegraphics[width = 4.1525in]{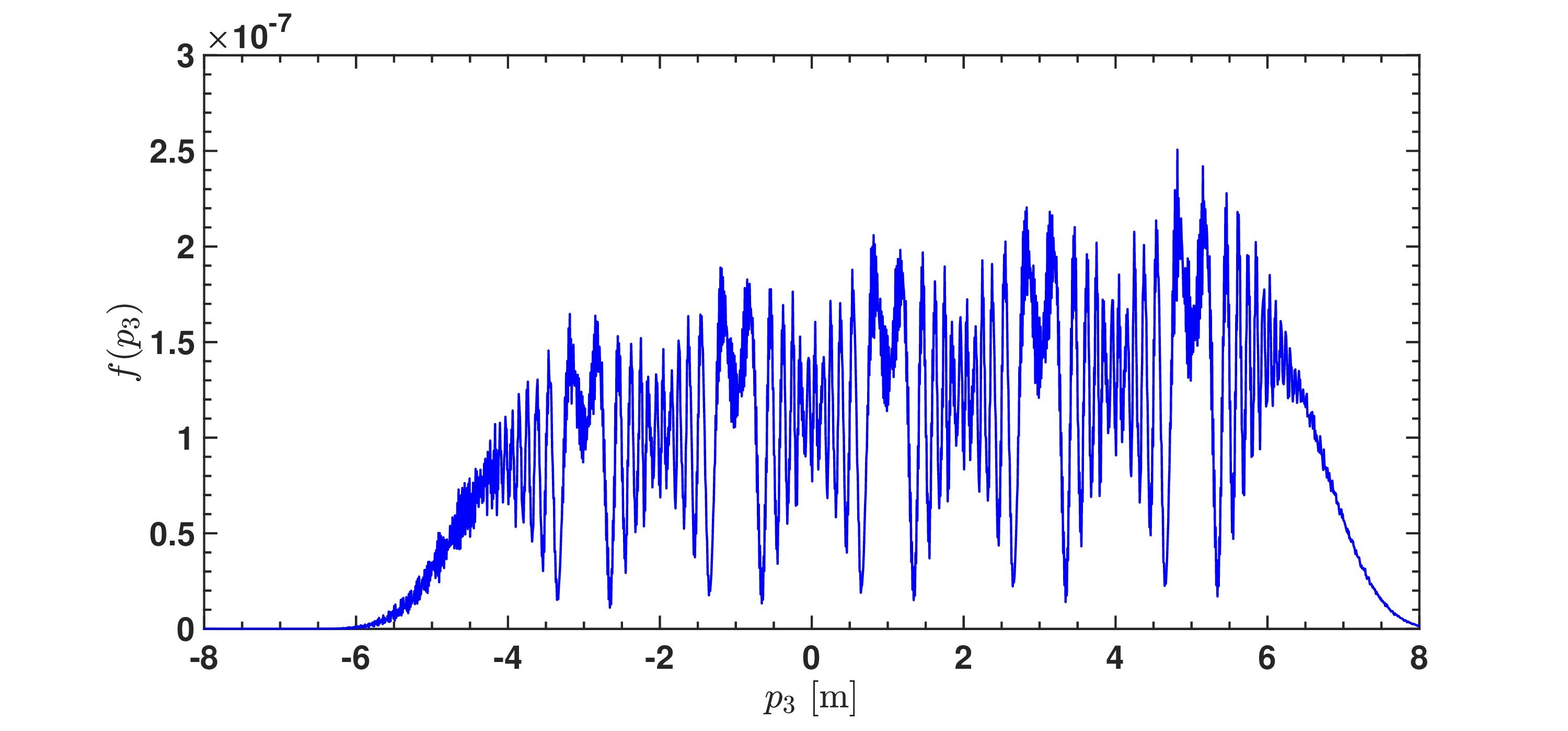}
\caption{The longitudinal momentum spectrum of created electron-positron pairs in an alternating-sign electric field $E(t)$ for $N=12$ and $E_a = 0.15 E_c$, $E_b = 0.2 E_c$. The transverse momentum is set to zero, and all quantities are expressed in units of the electron mass. The field parameters are $\tau = 20~[m^{-1}], T = 200.2~[m^{-1}]$.}
\label{n_12_E1_15_E2_20}
\end{center}
\end{figure}


\section{Results}
\label{sec:results}

We first investigate the longitudinal momentum distribution of electron–positron pairs produced in a train of \(N=6\) Sauter pulses. We begin with equal-amplitude pulse trains, for which \(E_a=E_b=E_0\) and hence \(\eta=1\). This symmetric configuration provides a reference for examining how amplitude asymmetry modifies the momentum-space interference structure. We then consider \(\eta<1\), keeping the other field parameters fixed, to investigate the effect of changing the relative strengths of successive pulses.


Figures~~\ref{n_6_samE_a0}-\ref{n_6_samE_b0} 
show the longitudinal momentum distribution \(f(p_3)\) for six-pulse trains with equal amplitudes, \(E_a=E_b=E_0\), corresponding to \(\eta=1\). For the symmetric configurations considered here, the distribution satisfies approximately \(f(p_3)=f(-p_3)\) and exhibits a dense, comb-like interference pattern. This structure is characteristic of coherent quantum interference and is analogous to the temporal multi-slit interference discussed in Ref.~\cite{Akkermans:2011yn}. The peaks arise from the coherent superposition of pair-production amplitudes associated with the individual pulses. As the common field amplitude increases from \(E_0=0.10E_c\) to \(0.20E_c\), the occupation probability increases substantially and the momentum-space profile changes, providing a reference for assessing the effects of amplitude asymmetry in the following cases.
\par
We now investigate how unequal pulse amplitudes modify the momentum-space interference pattern. Figures~\ref{n_6_E1_10_E2_15}–\ref{n_6_E1_15_E2_20} 
present the longitudinal momentum distributions for three amplitude ratios, \(\eta=2/3\), \(1/2\), and \(3/4\), respectively.

In contrast to the approximately symmetric distributions obtained for equal-amplitude pulse trains, these configurations exhibit asymmetry about $p_3 =0$, accompanied by changes in the locations and relative heights of the spectral maxima.  The asymmetry reflects the unequal occupation probabilities at opposite longitudinal momenta, whereas variations in the overall magnitude of the distribution represent a separate change in the pair-production probability. These two features should therefore be distinguished when assessing the effects of amplitude modulation.
For \((E_a,E_b)=(0.10,0.15)E_c\), Fig.~\ref{n_6_E1_10_E2_15} exhibits an asymmetric distribution with a modified arrangement of spectral maxima compared with the equal-amplitude reference in Fig.~\ref{n_6_samE_a5}, corresponding to \(E_0=0.15E_c\). 
Similarly, for \((E_a,E_b)=(0.10,0.20)E_c\), Fig.~\ref{n_6_E1_10_E2_20} displays several prominent maxima over a momentum interval that differs from that of the approximately symmetric distribution in Fig.~\ref{n_6_samE_b0}, obtained for \(E_0=0.20E_c\). These comparisons illustrate changes in spectral shape and momentum-space symmetry; however, because the asymmetric and reference configurations do not have identical pulse amplitudes, they do not isolate the effect of the amplitude ratio alone.
Figure~\ref{n_6_E1_15_E2_20}, corresponding to \((E_a,E_b)=(0.15,0.20)E_c\), exhibits an asymmetric momentum distribution with a broad envelope and pronounced oscillatory structure.

A comparison of Figs. 5 and 6, in which \(E_b=0.20E_c\) is held fixed while \(E_a\) increases from \(0.10E_c\) to \(0.15E_c\), illustrates how the momentum spectrum changes with the amplitude combination. The dominant maximum shifts, while the spectral envelope and peak structure also change. Since \(E_a\) and the amplitude ratio \(\eta\) vary simultaneously, this comparison does not separate the effect of \(\eta\) from that of the absolute field amplitude.



Taken together, Figs.~\ref{n_6_E1_10_E2_15}–\ref{n_6_E1_15_E2_20} show that unequal pulse amplitudes can break the reflection symmetry $f(p_3)=f(-p_3)$ of the spectrum and modify its detailed structure. However, disentangling the effects of the amplitude ratio \(\eta=E_a/E_b\) from those of the field strengths requires additional comparisons in which these parameters are varied independently.


\par
We next examine the dependence of the momentum distribution on the number of pulses by extending the analysis from \(N=6\) to \(N=12\), while keeping the pulse duration and temporal separation fixed. The additional pulses contribute coherently to the pair-production amplitude, thereby modifying the interference structure of the final momentum spectrum. This comparison also provides a useful reference for assessing how sensitive the predicted spectra are to deviations from an ideal pulse train. We therefore begin with an ideal twelve-pulse configuration, in which we prescribe the pulse amplitudes, durations, and temporal separations, before considering the effects of variations in the field-amplitude parameter.
\par
We begin with equal-amplitude pulse trains, for which \(E_a=E_b=E_0\). 
Figures~\ref{n_12_samE_a0}--\ref{n_12_samE_b0} show the longitudinal momentum distributions for \(E_0=0.10E_c\), \(0.15E_c\), and \(0.20E_c\), respectively. In all three cases, the distributions are approximately symmetric about \(p_3=0\), and multiple peaks appear because the pair-production amplitudes associated with different pulses interfere coherently. Although this approximate symmetry persists across the three field strengths, the detailed spectral profiles change considerably.

For \(E_0=0.10E_c\), the distribution consists of several narrow peaks with very small occupation probabilities. At \(E_0=0.15E_c\), the peaks become more prominent and extend over a broader momentum interval. 
For \(E_0=0.20E_c\), the spectrum exhibits two prominent maxima near \(p_3\approx\pm0.15m\), accompanied by a sequence of smaller side peaks across the plotted momentum interval. Thus, increasing the field amplitude changes not only the magnitude of the occupation probability but also the detailed arrangement and relative prominence of the momentum-space peaks. These equal-amplitude results provide a reference for identifying the changes associated with alternating pulse amplitudes.

We now consider pulse trains in which the amplitudes alternate between \(E_a\) and \(E_b\). Figures~\ref{n_12_E1_10_E2_15}--\ref{n_12_E1_15_E2_20} show the distributions for \((E_a,E_b)=(0.10,0.15)E_c\), \((0.10,0.20)E_c\), and \((0.15,0.20)E_c\), corresponding to amplitude ratios \(\eta=E_a/E_b=2/3\), \(1/2\), and \(3/4\), respectively. In contrast to the approximately symmetric distributions obtained for equal-amplitude pulses, the unequal-amplitude configurations exhibit asymmetric momentum distributions. They also display changes in the positions, relative heights, and overall envelopes of the spectral peaks. For \((E_a,E_b)=(0.10,0.15)E_c\), several broad maxima appear across an asymmetric momentum interval. For \((0.10,0.20)E_c\), the occupation probability varies noticeably across the momentum range, with larger values toward positive longitudinal momentum in the plotted distribution. For \((0.15,0.20)E_c\), the spectrum exhibits a broad envelope containing pronounced oscillatory peaks. These observations show that alternating the pulse amplitudes is associated with changes in both the momentum-space symmetry and the detailed interference pattern. However, because the field strengths differ among these configurations, the observed changes reflect the combined influence of the field amplitudes and their ratio; they cannot be attributed to \(\eta\) alone.
The comparison between the six- and twelve-pulse cases shows that the
distinction between approximately symmetric distributions for
equal-amplitude trains and asymmetric distributions for
unequal-amplitude trains persists when the pulse number is increased.
Nevertheless, the additional pulses do not simply reproduce the existing
spectral pattern: the locations and relative heights of the peaks depend
on the field parameters and the pulse sequence. Because the absolute
field strengths also differ among the unequal-amplitude configurations
compared, the dependence on \(\eta\) is not necessarily monotonic, and
the individual effects of the amplitude ratio and of the absolute field
strength cannot be isolated from these comparisons alone. The results
therefore establish a baseline for a more systematic investigation of
pulse-number dependence and of the sensitivity of the momentum spectra
to variations in the prescribed field parameters.

In realistic experiments, pulse-to-pulse variations in the field
amplitude, pulse duration, and temporal separation may modify the
momentum distribution by changing the relative contributions of
different pulses to pair production and their interference. Although
the present calculations assume an ideal pulse sequence, they provide a
reference for investigating these effects. Future work could introduce
controlled variations in the pulse parameters and compare the resulting
spectra with the ideal case to determine how the peak structure,
spectral widths, momentum-space asymmetry, and integrated
pair-production yield are affected. Such a comparison would help assess
the sensitivity of the predicted spectral features to imperfections in
the applied field and their potential observability in experiments.

Taken together, the results for \(N=12\) demonstrate that the momentum
distribution is sensitive to both the pulse amplitudes and their
temporal arrangement. For the finite pulse trains considered here
(\(N=6\) and \(N=12\)), increasing the pulse number sharpens the
interference features and enhances momentum-space selectivity, although
the detailed spectra change with the pulse configuration.

\section{Summary}
\label{sec:summary}

In this work we have investigated electron--positron pair production in
temporally structured electric fields, focusing on the effect of
pulse-amplitude modulation on the longitudinal momentum distribution.
Within the quantum kinetic framework we have calculated the momentum
spectra for alternating-sign Sauter pulse trains containing \(N=6\) and
\(N=12\) pulses, and compared equal-amplitude trains
(\(E_a=E_b=E_0\)) with unequal-amplitude trains
(\(\eta=E_a/E_b\neq1\)).

For equal-amplitude trains the calculated momentum distributions are
approximately symmetric about \(p_3=0\) and exhibit multiple peaks
arising from coherent interference between the contributions of
different pulses; their locations, relative heights, and overall
occupation probabilities depend on \(E_0\). For unequal-amplitude
trains the distributions become asymmetric about \(p_3=0\), and the
number, positions, and relative heights of the interference maxima
change with the amplitude combination. 

In particular, comparing configurations with fixed \(E_b=0.20E_c\) and \(E_a=0.10E_c\)with those having \(E_a=0.15E_c\) provides a controlled comparison of the spectral changes associated with varying \(E_a\) at fixed \(E_b\). The resulting changes in the envelope and peak structure demonstrate the sensitivity of the momentum distribution to the chosen amplitude combination. However, the effects of the amplitude ratio and the absolute field strengths cannot be separated in this comparison.

The resulting changes in the envelope and
peak structure of the spectrum show that the momentum-space structure
depends on \(\eta\), and not only on the effective field strength. The
comparison between \(N=6\) and \(N=12\) shows that these qualitative
features persist for the two pulse numbers considered, although the
detailed spectra depend on the effective field strengths and on the
pulse configuration.

The present analysis uses a prescribed temporal field profile within
the spatially homogeneous approximation. Although this framework
allows us to isolate the effects of amplitude modulation, it does not
establish the experimental feasibility of generating the specific
pulse sequences considered here. An important direction for future
work is to investigate the sensitivity of the predicted spectra to
pulse-to-pulse amplitude variations, timing jitter, and
pulse-duration fluctuations. Extending the analysis to electromagnetic
fields with finite spatial extent would also help assess the
limitations of the homogeneous-field approximation. Such
investigations could establish which spectral features remain
identifiable under deviations from the idealized pulse sequence, and
clarify their relevance to realistic laser configurations.
\section{Acknowledgments}
Deepak Sah gratefully acknowledges the financial support from Homi Bhabha National Institute (HBNI) for carrying out this research work.

\bibliographystyle{apsrev4-2}

\end{document}